%% file: main.tex
\documentclass[11pt,a4paper]{article}

\usepackage[T1]{fontenc}
\usepackage[utf8]{inputenc}
\usepackage{lmodern}
\usepackage[margin=2.5cm]{geometry}
\usepackage{microtype}
\usepackage{graphicx}
\usepackage{booktabs}
\usepackage{amsmath}
\usepackage{amssymb}
\usepackage{amsthm}
\usepackage{stmaryrd}
\usepackage{tikz}
\usetikzlibrary{positioning, arrows.meta}
\usepackage{xcolor}
\usepackage[numbers,sort&compress]{natbib}
\usepackage{authblk}
\usepackage[hidelinks]{hyperref}
\usepackage{orcidlink}

\theoremstyle{plain}
\newtheorem{proposition}{Proposition}
\theoremstyle{definition}
\newtheorem{definition}{Definition}

\title{Scenarios as Modelling Unit for Grammar-Constrained Model Generation with Large Language Models}

\author[1,2]{Milliam Maxime Zekeng Ndadji\,\orcidlink{0000-0002-0417-5591}}
\author[1,2,3]{Franck Bruno Tonle Noumbo\,\orcidlink{0000-0003-3682-774X}}
\affil[1]{Department of Mathematics and Computer Science, Faculty of Sciences, University of Dschang, Dschang, Cameroon}
\affil[2]{Institute for Digital Systems and Innovation in Africa (IDSIA), Cameroon}
\affil[3]{International Center for Tropical Agriculture (CIAT), Dakar, Senegal}
\affil[ ]{\texttt{ndadji.maxime@univ-dschang.org}, \texttt{ftonle@cgiar.org}}

\date{Preprint, December 2026}

\begin{document}

\maketitle

\input{sections/abstract}


\noindent\textbf{Replication package:} \url{https://doi.org/10.5281/zenodo.24738659}

\input{sections/introduction}
\input{sections/background}
\input{sections/related-work}
\input{sections/method}
\input{sections/study-design}
\input{sections/results}

\input{sections/discussion}
\input{sections/conclusions}

\section*{Declarations}

\noindent\textbf{Funding.} This research did not receive any specific grant from funding agencies in the public, commercial, or not-for-profit sectors.

\noindent\textbf{Data and code availability.} The implementation of SGMS, the administrative processes and the reference state machines written for this study, the raw outputs of all the calls to the language models, the scored results and the analysis scripts are available in the replication package (\url{https://doi.org/10.5281/zenodo.24738659}). The public benchmarks are included when their licence allows it (FSM-Bench-20, Calamo et al.); the benchmark of Kourani et al. is obtained from its original repository with a script of the package.

\noindent\textbf{Competing interests.} The authors declare that they have no known competing financial interests or personal relationships that could have appeared to influence the work reported in this paper.

\noindent\textbf{Author contributions (CRediT).} Milliam Maxime Zekeng Ndadji: Conceptualization, Methodology, Software, Investigation, Data curation, Formal analysis, Writing (original draft). Franck Bruno Tonle Noumbo: Validation, Data curation, Writing (review and editing).

\noindent\textbf{Use of generative AI.} During the preparation of this work, the authors used Claude (Anthropic) in order to assist with the implementation of the experiments and with the drafting and editing of the manuscript. The large language models of OpenAI evaluated in this study were used only as the objects of the experiment. After using these tools, the authors reviewed and edited the content as needed and take full responsibility for the content of the publication.

\bibliographystyle{plainnat}
\bibliography{bibliography}

\end{document}

%% file: sections/abstract.tex
\begin{abstract}\noindent
 \textbf{Context}:
 Large language models are increasingly used to turn textual descriptions into models (process models, domain models, state machines) that engineers then check, transform or execute.

\noindent \textbf{Gap}:
 Models written directly by language models are often malformed or unfaithful to their description, and the existing remedies (constrained decoding, validation and repair) still leave the expert with an abstract model to review.

\noindent \textbf{Objective}:
 A method in which the language model never writes the abstract model, and a measure of what it brings over direct generation.

\noindent \textbf{Method}:
 In SGMS (Scenario-Grounded Model Synthesis), the language model writes concrete scenarios under a grammar specialised to the vocabulary of the system, a deterministic synthesiser abstracts them into the model, and diagnostics illustrated by concrete witnesses drive the repair of the scenarios. We instantiate it on LSAWfP process models, UML class diagrams and finite state machines, and compare it on four benchmarks (97 descriptions, 9\,470 runs, two OpenAI models) with direct generation (unconstrained, under grammar, with repair) and with discovery from generated traces.

\noindent \textbf{Contributions}:
 The method and its three-component instantiation recipe; three instantiations; reference state machines for FSM-Bench-20; an evaluation protocol common to the three languages, with a simulated expert. SGMS always yields a model of the language and clearly outperforms unconstrained generation (run F1 of state machines [0.66--0.91] against [0.15--0.50]), but only matches generation under grammar and with repair. On administrative processes, reviewing three scenarios detects 88\% of wrong models without false alarm, whereas reviewing the model raises false alarms on 64\% of correct ones.

\noindent \textbf{Limitations}:
 Descriptions of moderate size, in English; bounded behavioural semantics; a perfect simulated expert; models of a single provider; the inference from examples under-generalises multiplicities and interleavings.

\noindent \textbf{Implications}:
 Tool builders should constrain language models by a grammar and can show experts the scenarios of a model rather than the model itself; researchers can reuse the recipe, the references and the protocol.
\end{abstract}

%% file: sections/introduction.tex
\section{Introduction}\label{sec:Introduction}
Model-Driven Engineering (MDE) places models at the centre of software development: business processes, domain structures and reactive behaviours are specified in modelling languages, then checked, transformed and, in many cases, executed \cite{dumas2018fundamental}. The production of these models is a costly activity, which requires an analyst who understands both the system (generally described in natural language by the people who know it) and the formal language in which the model must be written. The ambition of producing such models directly from textual descriptions is not new: natural-language processing pipelines have been proposed for process models \cite{friedrich2011process} and for domain models \cite{arora2016extracting}. Large Language Models (LLMs) have revived it, and studies have shown that general-purpose LLMs can generate process models \cite{grohs2023large, kourani2024process, kourani2025evaluating}, domain models \cite{camara2023assessment, chen2023automated, calamo2025assessing} and state machines \cite{andres2026fsmbench} from text.

\subsection*{Problem statement}
The evaluations of these generators agree on one point: the models written by LLMs are frequently malformed (syntax errors, references to undefined elements, violations of the rules of the language) or unfaithful to the description (missing elements, wrong orderings, parallel branches modelled as sequences, wrong multiplicities, etc.) \cite{kourani2025evaluating, lauer2026assessing, calamo2025assessing}. Two families of remedies have been proposed. The first constrains the decoding of the LLM by the grammar or the metamodel of the language, so that the output is syntactically valid, or even consistent with the metamodel \cite{netz2024grammar, chen2026metamodel}. The second validates the generated model after the generation and returns the diagnostics to the LLM, which repairs the model \cite{kourani2024process, ma2025metamodel}. Both families keep the same division of labour: the LLM writes the abstract model, and a human expert must finally review this abstract model, a task that requires a command of the notation that the people who know the system often do not have.

\subsection*{Research objective}
This work is interested in another division of labour. Designers and domain experts reason easily on concrete cases (an execution of a process, a configuration of objects, a run of a machine) and with difficulty on the abstractions that generate them. Several modelling approaches have exploited this observation: in LSAWfP \cite{zekeng2020alanguage, ndadji2020language}, the designer writes the \textit{representative artifacts} of a process (its execution scenarios) and the grammatical model is derived from them; in example-driven meta-modelling, the metamodel is inferred from object fragments \cite{lopezfernandez2015example}; in automata learning, a machine is inferred from runs \cite{oncina1992inferring}. Our objective is to transpose this philosophy to the generation of models by LLMs: the LLM writes scenarios, a deterministic algorithm writes the model.

\subsection*{Study context}
We propose SGMS (\textit{Scenario-Grounded Model Synthesis}), a method in four stages: (1) the LLM declares the vocabulary of the system, then writes concrete scenarios under a grammar specialised to this vocabulary; (2) a deterministic synthesiser abstracts the scenarios into a model of the target language, and reports the scenarios that cannot belong to the same well-formed model; (3) the synthesised model is checked against the static rules of the language and against declarative constraints extracted from the description by a separate call; (4) every diagnostic is returned to the LLM with a concrete witness (a scenario of the model that violates a constraint, or the scenario that the model fails to admit), and the LLM corrects its scenarios. We instantiate SGMS on three modelling languages of different nature: LSAWfP, whose process models are grammars; UML class diagrams, for domain models; and finite state machines. The evaluation uses existing benchmarks (the process descriptions of Kourani et al. \cite{kourani2025evaluating}, the domain descriptions distributed by Calamo et al. \cite{calamo2025assessing} and the requirements of FSM-Bench-20 \cite{andres2026fsmbench}), together with a set of administrative processes in which the views of the actors are specified; the LLMs are models of OpenAI, whose API accepts context-free grammars as output constraints.

\subsection*{Contribution statement}
The contributions of this paper are the following:

\noindent 1) The SGMS method, together with a \textit{recipe} that states what a modelling language must provide to accommodate it (a scenario grammar, a synthesiser and a checker with witnesses), the five properties expected from the synthesiser, and when the method applies.

\noindent 2) Three instantiations of the method (LSAWfP, class diagrams, state machines), whose synthesisers are shown to satisfy these properties, with an explicit account of their limits, of the way the LLM is constrained to the grammars, and of the biases that this constraint introduces.

\noindent 3) An evaluation protocol common to the three languages, with behavioural scores computed on the semantics of the models, a simulated expert that compares the review of scenarios with the review of models, and reference state machines for the twenty systems of FSM-Bench-20, which were distributed without them.

\noindent 4) A controlled experiment that compares SGMS with direct generation (without constraint, under grammar, and with validation and repair) and with the discovery of process models from generated traces, and that measures the contribution of each stage of the method and its cost.
The experiment shows that SGMS always yields a model of the language and is much better than the unconstrained generation, but that it only reaches, without exceeding it, the quality of the generation under grammar and of the generation with validation and repair; the scenarios it produces are, however, a better support for the validation of the model: on the administrative processes, a simulated expert who reviews three scenarios detects almost as many wrong models as by reviewing the model, without ever questioning a correct one.

\noindent\textbf{Organisation of the manuscript}: section \ref{sec:Background} recalls the notions used in the paper and section \ref{sec:RelatedWork} positions the work with respect to the literature. Section \ref{sec:Method} presents SGMS and its three instantiations. Section \ref{sec:Design} describes the design of the study, whose results are presented in section \ref{sec:Results} and discussed, together with the threats to their validity, in section \ref{sec:Discussion}. Section \ref{sec:Conclusions} concludes.

%% file: sections/background.tex
\section{Background}\label{sec:Background}
In this section, we briefly recall the three modelling languages on which SGMS is instantiated (sec. \ref{sec:bg-lsawfp} to \ref{sec:bg-fsm}) and the grammar-constrained decoding of LLMs (sec. \ref{sec:bg-gcd}).

\subsection{LSAWfP, Representative Artifacts and Grammatical Models of Workflow}\label{sec:bg-lsawfp}
LSAWfP \cite{zekeng2020alanguage, ndadji2020language} is a language for the specification of \textit{administrative} processes, i.e. processes whose cases are all known and predictable (the peer review of a paper, the processing of an insurance claim, etc.). Its originality is to take the \textit{scenario} as modelling unit: each execution scenario of a process is represented by a tree called \textit{artifact}, in which each node is a task and each hierarchical decomposition (a node and its sons) is a scheduling. The task associated with the parent node is executed before those associated with the sons, the latter being executed in sequence or in parallel according to an annotation of the decomposition. Since iterations make the set of scenarios infinite, the designer only writes the \textit{representative} artifacts of the process: every branch is pruned at the first node that repeats the label of one of its ancestors. A grammar is then extracted from the representative artifacts:
\begin{definition}\label{def:gmwf}
A \textbf{Grammatical Model of Workflow} (GMWf) is a triplet $\mathbb{G}=\left(\mathcal{S},\mathcal{P},\mathcal{A}\right)$ where $\mathcal{S}=\mathcal{T}\cup\mathcal{T}_{Struc}$ is a finite set of \textbf{grammatical symbols} (the \textbf{tasks} $\mathcal{T}$ and the \textbf{(re)structuring symbols} $\mathcal{T}_{Struc}$), $\mathcal{A}\subseteq\mathcal{S}$ is the set of \textbf{axioms} and $\mathcal{P}$ is a finite set of \textbf{productions} of the form $X_0\rightarrow X_1\fatsemi\cdots\fatsemi X_n$ (\textit{is sequential to}) or $X_0\rightarrow X_1\parallel\cdots\parallel X_n$ (\textit{is parallel to}), with $n\geq 0$.
\end{definition}
Several $X$-productions denote alternative continuations after the execution of $X$, and a production $X\rightarrow X$ denotes an iteration on $X$. An LSAWfP specification $\mathbb{W}_f=\left(\mathbb{G},\mathcal{L}_{P_k},\mathcal{L}_{\mathcal{A}_k}\right)$ adds to the GMWf the list of the actors of the process and their \textit{accreditations}; in particular, the \textit{view} of an actor is the set of symbols that the actor can read, and every actor reads the tasks it executes \cite{ndadji2020language}. The views are at the heart of the decentralised execution of LSAWfP models, in which each actor only receives partial replicas of the artifact restricted to its view \cite{zekeng2021projection}. It has been established that non-recursive LSAWfP models are structured workflows \cite{ndadji2023non}.

Throughout the paper, we use as illustration the peer-review process that serves as running example in the works on LSAWfP \cite{ndadji2020language}. A submitted paper is pre-validated by the editor in chief ($A$), who either rejects it ($B$) or hands it to an associate editor who chooses referees ($C$); two referees are contacted in parallel, possibly several times ($E_1$, $E_2$); each referee accepts the review ($G_i$), downloads the paper ($H_i$) and submits a report ($I_i$); the associate editor writes a synthesis ($F$) and the editor in chief notifies the final decision ($D$). In the textual notation used in this paper, two of its representative artifacts are
\[
A(\fatsemi\, B, D) \qquad\text{and}\qquad A(\fatsemi\, C(\fatsemi\, S_1(\parallel\, E_1(E_1), E_2(G_2(\fatsemi\, H_2, I_2))), F), D)
\]
where $X(\fatsemi\, Y, Z)$ (resp. $X(\parallel\, Y, Z)$) denotes a node $X$ whose sons $Y$ and $Z$ are executed in sequence (resp. in parallel), and where the leaf $E_1$ under $E_1$ marks the iteration on $E_1$. From all its representative artifacts, one extracts, among others, the productions $A\rightarrow B\fatsemi D$, $A\rightarrow C\fatsemi D$, $C\rightarrow S_1\fatsemi F$, $S_1\rightarrow E_1\parallel E_2$ and $E_1\rightarrow E_1$.

\subsection{Domain Models}\label{sec:bg-classes}
Domain models describe the concepts of a domain and their relations, generally as UML class diagrams: classes with typed attributes, enumerations, specialisations, and associations whose ends carry multiplicities \cite{calamo2025assessing}. Their semantics is the set of the object configurations (instances) that conform to them. Example-driven meta-modelling \cite{lopezfernandez2015example} inverts the usual process: domain experts draw object fragments, from which a class diagram (a metamodel) is inferred, the experts being only asked to validate or annotate the inferred elements.

\subsection{Finite State Machines}\label{sec:bg-fsm}
A finite state machine is made of states, an initial state, events and transitions $s\xrightarrow{e[g]}t$, where the optional guard $g$ is a condition that must hold for the transition to fire \cite{andres2026fsmbench}. Its semantics is the set of its runs from the initial state. The inference of a machine from example runs is the object of automata learning: passive algorithms such as RPNI build a machine from positive and negative examples \cite{oncina1992inferring}, while active algorithms query an oracle \cite{vazquezchanlatte2024lstarlm}.

\subsection{Grammar-Constrained Decoding}\label{sec:bg-gcd}
An LLM generates its output token by token. Grammar-constrained decoding masks, at each step, the tokens that cannot extend the current output into a word of a given context-free grammar, so that the final output belongs to the language of the grammar \cite{geng2023grammar, willard2023efficient, dong2024xgrammar}. The technique is available for open-weight models executed locally and, since 2025, in the API of OpenAI, whose \textit{custom tools} accept a grammar in a subset of the Lark syntax, enforced on the side of the provider by the LLGuidance engine \cite{openai2025gpt5params, llguidance2025}. This is the mechanism used in this paper.

%% file: sections/related-work.tex
\section{Related Work}\label{sec:RelatedWork}
In this section, we present the works closest to ours. As usual in similar works, for each of them, we briefly describe its principle and identify the similarities and the differences with the approach presented in this paper.

\subsection{Generation of Models by LLMs}
The generation of models from text predates LLMs. Friedrich et al. \cite{friedrich2011process} generate BPMN models from process descriptions with a pipeline of linguistic analyses, and Arora et al. \cite{arora2016extracting} extract domain models from requirements with extraction rules; in both cases, the model is built by rules from the text itself, and the coverage of the rules limits the descriptions that can be handled. Since the advent of LLMs, Cámara et al. \cite{camara2023assessment} and Chen et al. \cite{chen2023automated} have studied the ability of general-purpose LLMs to produce UML class diagrams, and observed frequent omissions and wrong relations, which motivate the benchmarks of domain models used below. For process models, Grohs et al. \cite{grohs2023large} have shown that GPT-4 can produce process models when it is asked to use an intermediate notation that is easy to parse. Kourani et al. \cite{kourani2024process} let the LLM write code that builds a POWL model through a library, the errors raised during its execution being returned to the LLM; they have also proposed a benchmark of twenty processes described at three levels of detail, with reference models, and an evaluation of sixteen LLMs on it \cite{kourani2025evaluating}, which we reuse. Lauer et al. \cite{lauer2026assessing} and Drakopoulos et al. \cite{drakopoulos2026llms} evaluate the quality of BPMN models generated by LLMs. A different route consists in producing an event log from the text and discovering a model from it with a process-discovery algorithm: Seeth et al. \cite{seeth2026automated} fine-tune LLMs to turn unstructured documents into event logs for process mining. This route is close to ours in that the model is computed by an algorithm, but its scenarios are flat traces, produced without grammar, checks or repair, and the discovery algorithm generalises the behaviour in ways that the LLM does not control. We include this route as a baseline (condition $TR$). For domain models, Calamo et al. \cite{calamo2025assessing} assess LLMs on forty-five domain descriptions with reference class diagrams, which we reuse; for state machines, Andrés \cite{andres2026fsmbench} proposes FSM-Bench-20, twenty systems described by numbered requirements, together with a pipeline that checks the structural validity of the generated machines. Unlike all these works, we do not seek to measure the competences of LLMs in a notation, but to measure what a change in the division of labour between the LLM and deterministic algorithms brings, on three languages.

\subsection{Constrained Generation, Validation and Repair}
Netz et al. \cite{netz2024grammar} have applied grammar masking to textual DSLs and observed a strong improvement of the syntactic correctness of the generated models; their evaluation stops at the syntactic level, which corresponds to our condition $G$. Chen et al. \cite{chen2026metamodel} check during the decoding that a partial model can still be completed into a model consistent with its metamodel, which requires the control of the decoding. Ma et al. \cite{ma2025metamodel} combine a decoding constrained by a schema specialised to each task, a validation of the generated model, a repair loop and constraints extracted from the specifications by an LLM, on three industrial domains; the closest condition of our study is $DR$, in which the LLM writes the model under a grammar specialised to the vocabulary and repairs it from the diagnostics. The repair of generated programs from counterexamples given by a verifier is also common \cite{tihanyi2024esbmcai}. SGMS reuses these techniques (constrained decoding, validation, diagnostic-guided repair), but applies them to scenarios instead of models: the grammar constrains the scenarios, the model is computed, and the counterexamples are scenarios.

\subsection{Scenarios, Examples and Learning}
Writing scenarios rather than models is the principle of the LSAWfP methodology \cite{ndadji2020language} and of example-driven meta-modelling \cite{lopezfernandez2015example}; in both cases, the scenarios or examples are written by humans. Recent works use LLMs in the opposite direction, to generate instances of a given domain model \cite{coman2026llm}. In automata learning, $L^*LM$ \cite{vazquezchanlatte2024lstarlm} uses an LLM as an oracle that answers the membership queries of an active learning algorithm from a natural-language description. SGMS shares with $L^*LM$ the idea of leaving the abstraction to an algorithm, but the LLM is the author of the scenarios rather than an oracle, the synthesis is passive, and the method is defined for several languages through a common recipe. To our knowledge, no work combines scenarios written by an LLM under a grammar, a deterministic synthesis specific to each language, and a repair of the scenarios guided by concrete witnesses.

%% file: sections/method.tex
\section{The SGMS Method}\label{sec:Method}
In this section, we present SGMS. We first state the recipe that a modelling language must satisfy to accommodate the method, and the properties expected from its synthesiser (sec. \ref{sec:recipe}); then we describe the four stages of the method (sec. \ref{sec:stages}) and how the LLM is concretely constrained by a grammar (sec. \ref{sec:constraining}); we present its three instantiations, with the properties of their synthesisers and their limits (sec. \ref{sec:inst-lsawfp} to \ref{sec:inst-fsm}), and we finally discuss the design of the checks and of the repair (sec. \ref{sec:repair-design}). Table \ref{tab:examples} illustrates, for each language, a scenario and what the synthesiser makes of it.

\subsection{Recipe: What a Modelling Language Must Provide}\label{sec:recipe}
Let $\mathcal{L}$ be a modelling language. SGMS applies to $\mathcal{L}$ when the three following components can be given:
\begin{enumerate}
	\item[(C1)] a \textbf{vocabulary} $\Sigma$ of the system (its named elements: actors and tasks, classes, states and events), declared first, and a context-free \textbf{scenario grammar} $G^{\Sigma}_{sc}$ specialised to $\Sigma$, in which a set of concrete scenarios of the system can be written;
	\item[(C2)] a deterministic \textbf{synthesiser} $\sigma$ that maps every set of scenarios $Sc$ to a model $\sigma(Sc)$ of $\mathcal{L}$, together with the list of the \textit{conflicts} of $Sc$ (scenarios that cannot belong to the same well-formed model);
	\item[(C3)] a \textbf{checker} that decides, on a model $m$, the static rules of $\mathcal{L}$ and a set of declarative constraints, and that returns for each violated constraint a \textbf{witness}: a scenario of $m$ that violates it, or a scenario that $m$ should admit and does not.
\end{enumerate}
The recipe excludes the languages in which models cannot be reasonably illustrated by scenarios (for instance, languages of non-functional properties), and those for which no deterministic synthesiser is known. It does not require the synthesiser to be complete: a scenario set may describe less than the intended system, and the role of stages 3 and 4 is precisely to detect and correct such gaps.

\noindent\textbf{Properties expected from a synthesiser.} Let $Sc$ be a set of scenarios over $\Sigma$ and $\llbracket m \rrbracket$ the set of scenarios that a model $m$ admits (its runs, its derivations, its instances). We expect $\sigma$ to satisfy the five following properties, which the three synthesisers of this paper satisfy (Propositions \ref{prop:lsawfp} to \ref{prop:fsm}):
\begin{enumerate}
	\item[(P1)] \textit{determinism}: $\sigma(Sc)$ depends only on the set $Sc$, and not on the order of its scenarios nor on any random choice, at least when $Sc$ has no conflict;
	\item[(P2)] \textit{consistency}: when $Sc$ has no conflict, every scenario of $Sc$ is admitted by the model, i.e. $Sc \subseteq \llbracket \sigma(Sc) \rrbracket$;
	\item[(P3)] \textit{least generalisation}: every element of $\sigma(Sc)$ (a production, a transition, an association and its multiplicities) is justified by at least one scenario, so that the model only generalises the scenarios in the ways that the modelling language itself imposes;
	\item[(P4)] \textit{well-formedness by construction} of a stated subset of the static rules of $\mathcal{L}$, which therefore need not be checked;
	\item[(P5)] \textit{monotonicity}: if $Sc \subseteq Sc'$ and $Sc'$ has no conflict, every element of $\sigma(Sc)$ is an element of $\sigma(Sc')$, possibly with weaker multiplicities; adding a scenario to repair a missing behaviour thus never removes a behaviour that was already there.
\end{enumerate}
(P1) and (P2) make the result reproducible and faithful to what the LLM wrote; (P3) makes every element of the model traceable to a concrete case, which is what an expert reviews; (P4) moves part of the validation from the LLM to the algorithm; (P5) makes the repair incremental. (P3) has a price, which we make explicit: a synthesiser that invents nothing cannot recover a behaviour that no scenario shows. More permissive synthesisers exist (the state merging of RPNI \cite{oncina1992inferring}, for instance, generalises runs into loops); we exclude them from this work because their generalisations are not traceable to a scenario.

\subsection{The Four Stages}\label{sec:stages}
\begin{figure}[ht!]
	\centering
	\resizebox{\textwidth}{!}{%
	\begin{tikzpicture}[every node/.style={font=\small}, >=Stealth,
		box/.style={draw, rounded corners, align=center, minimum height=1cm, text width=2.5cm}]
		\node (d) at (0,0) {$d$};
		\node[box] (s1a) at (1.9,0) {(1a) vocabulary\\$\Sigma$};
		\node[box] (s1b) at (5.0,0) {(1b) scenarios\\$Sc$ under $G^{\Sigma}_{sc}$};
		\node[box] (s2) at (8.1,0) {(2) synthesis\\$m=\sigma(Sc)$};
		\node[box] (s3) at (11.2,0) {(3) checks\\rules, $\mathcal{C}$};
		\node (m) at (13.4,0) {$m$};
		\node[box] (c) at (11.2,-2.2) {(3a) constraints\\$\mathcal{C}$ from $d$};
		\node[box] (s4) at (6.5,-2.2) {(4) repair of\\the scenarios};
		\draw[->] (d) -- (s1a);
		\draw[->] (s1a) -- (s1b);
		\draw[->] (s1b) -- (s2);
		\draw[->] (s2) -- (s3);
		\draw[->] (s3) -- node[above, font=\scriptsize]{ok} (m);
		\draw[->] (c) -- (s3);
		\draw[->] (d) |- (0,-3.4) -| (c);
		\draw[->] (s2.south) -- node[left, font=\scriptsize, pos=0.5]{conflicts} (8.1,-1.3) -| (s4.north);
		\draw[->] ([xshift=-8mm]s3.south) -- node[left, font=\scriptsize, pos=0.5]{witnesses} ([xshift=-8mm]s3.south |- 0,-1.6) -| ([xshift=6mm]s4.north);
		\draw[->] (s4.west) -| (s1b.south);
	\end{tikzpicture}}
	\caption{Overview of SGMS. The numbers refer to the stages of the method.}
	\label{fig:overview}
\end{figure}
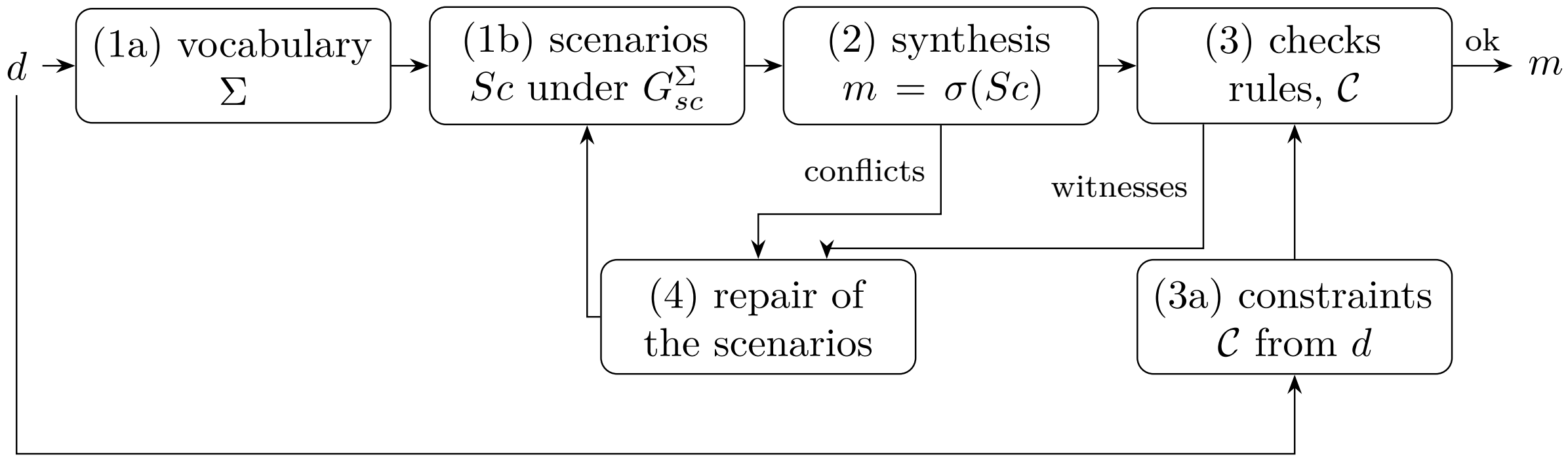

SGMS takes as input the textual description $d$ of a system and produces a model $m$ of this system in $\mathcal{L}$ (fig. \ref{fig:overview}).

\noindent\textbf{Stage 1: vocabulary and scenarios.} A first call, constrained by the grammar of the declarations of $\mathcal{L}$, produces the vocabulary $\Sigma$. The scenario grammar is then specialised to $\Sigma$: the identifiers, defined in the generic grammar by regular expressions, are replaced by the finite set of the declared names. A second call, constrained by $G^{\Sigma}_{sc}$, produces the scenarios. By construction, a scenario can only mention declared elements. The instructions of this call require the scenarios to cover the variation points of the description: one scenario for each branch of an exclusive choice, the elements that the description does not order with respect to each other written as unordered, a scenario in which a repeated element occurs twice, and a scenario with and a scenario without each optional element (for class diagrams, an object with several links and an object without the link when the multiplicity allows it). The conditions that generate the model or the traces directly receive the same requirement, stated in the terms of their own notation, so that the comparison does not depend on this instruction.

\noindent\textbf{Stage 2: synthesis.} The synthesiser computes $m=\sigma(Sc)$ and the conflicts of $Sc$. The LLM never writes $m$: the properties that $\sigma$ guarantees (for instance, that every symbol of a grammar has a production, or that a machine is deterministic) hold whatever the scenarios.

\noindent\textbf{Stage 3: checks.} The model is checked against the static rules of $\mathcal{L}$ that $\sigma$ does not guarantee by construction, then against a set $\mathcal{C}$ of declarative constraints. The constraints are extracted from $d$ by a separate call, which receives the description and the vocabulary and whose output is itself constrained by a grammar specialised to $\Sigma$; they state facts that the description makes explicit (``the request for quotations is sent to the two suppliers in parallel'', ``a loan concerns exactly one copy'', ``an incorrect PIN leaves the machine in the same state'') independently of any model.

\noindent\textbf{Stage 4: repair of the scenarios.} When a conflict or a violation is found, the LLM receives the description, its current scenarios and the list of the diagnostics, each of which is illustrated by a witness written in the scenario syntax, and it returns a corrected set of scenarios under the same grammar. Since the constraints are themselves produced by an LLM and can be wrong, the LLM is explicitly asked to correct only the problems it considers real. The loop stops when no diagnostic remains or after $R$ rounds (here $R=3$). The result of the run is the best candidate met in the loop, not the last one: the candidates are ordered by the number of static problems, then by the number of violated constraints, and the earliest one wins a tie. A wrong constraint therefore cannot make a correct model worse by forcing successive repairs; the same rule applies to the conditions that repair the model directly. When a diagnostic concerns the vocabulary itself (a missing specialisation, for instance), the vocabulary is regenerated before the scenarios.

The division of labour that results from these stages is the main methodological point of SGMS: the LLM is in charge of what it does best (reading a text and telling concrete stories about the system), the algorithms are in charge of the abstraction and of the guarantees, and the diagnostics are expressed in the same concrete terms as the scenarios. The same property makes the validation by a domain expert easier: what is submitted to the expert is a set of concrete cases, not an abstract model. Section \ref{sec:Design} evaluates both aspects.

\subsection{Constraining the LLM to a Grammar}\label{sec:constraining}
Grammar-constrained decoding (sec. \ref{sec:bg-gcd}) is used for every call of SGMS, and concretely as follows. Let's consider the turnstile of section \ref{sec:inst-fsm}.
\begin{enumerate}
	\item The generic scenario grammar of the language is written in the subset of the Lark notation accepted by the provider. Its identifiers are terminals defined by regular expressions; for state machines, for instance, \texttt{STATE:\ /[A-Z][A-Za-z0-9]\{0,29\}/}, and a run is \texttt{run:\ "run " STATE step+ NL} with \texttt{step:\ " -" EVENT guard? "-> " STATE}.
	\item Once the vocabulary is known, the grammar is specialised: each identifier terminal is replaced by the finite alternation of the declared names, here \texttt{STATE:\ "Locked" | "Unlocked"} and \texttt{EVENT:\ "coin" | "push"}. The size of the grammar grows linearly with the vocabulary.
	\item The call to the API declares a single \textit{custom tool} whose input format is this grammar, and forces the LLM to call it (parameter \texttt{tool\_choice}). The LLM may first reason freely, in tokens that are not returned and are not constrained; the input of the tool call is then generated under the grammar.
	\item On the side of the provider, the LLGuidance engine maintains, while this input is generated, the state of a parser for the prefix already produced, and computes at each step the set of the tokens of the vocabulary of the LLM that can extend this prefix into a word of the grammar; the other tokens are excluded before sampling. After \texttt{run Locked -}, for example, only the tokens that begin \texttt{coin} or \texttt{push} remain possible.
	\item The text of the tool call is returned and parsed by our own parser of the same grammar. If the generation is cut by the limit of output tokens, the text is only a prefix of a word of the grammar; the answer of the call is then rejected like any unparsable answer. In the campaign, a call was cut in this way in 7 of the 9\,470 runs; in all of them, another call of the same run had produced a candidate, so that no run ended without a model for this reason.
\end{enumerate}
Since the grammars are enforced by the provider, we validate them offline with the same engine and a byte-level tokeniser of the family used by the provider: every grammar is compiled, and the worked examples of the instructions must be accepted. The subset of Lark imposes some choices: the keywords are written in lower case so that they cannot be taken for identifiers, the layout (spaces, line breaks) is explicit, and no priority between terminals is available.

\noindent\textbf{Alternatives.} Three other means can enforce a format. (1) Generating freely, then parsing and asking again in case of failure: it is the condition $U$, completed by the repair in $DR$; it costs calls and gives no guarantee. (2) Structured outputs under a JSON schema, offered by more providers: the scenarios would then be JSON documents, whose names can be restricted by enumerations; the guarantee is the same, but the documents are longer and further from the usual notation of the language. (3) Constrained decoding on an open-weight model executed locally \cite{willard2023efficient, dong2024xgrammar}, which gives full control over decoding and an exact reproducibility, but restricts the choice to the models whose weights are published. SGMS only requires that the output of the LLM belong to the language of a grammar, and can use any of these means.

\noindent\textbf{Biases.} Constraining the decoding has four consequences that we make explicit. First, it distorts the distribution of the LLM: the probability of the excluded tokens is redistributed over the allowed ones at each step, without regard to what the LLM would have written afterwards, so that the output can be grammatical but unlikely for the LLM \cite{park2024grammar}; format restrictions have also been reported to lower the reasoning abilities of LLMs \cite{tam2024let}. To limit this effect, the LLM may reason before the constrained call, and its instructions contain a worked example in the notation; we did not measure the residual distortion. Second, the specialisation of the grammar forbids the LLM to mention, in its scenarios, an element that it forgot to declare: an error of the vocabulary propagates to the scenarios, and is only corrected when a diagnostic leads to the regeneration of the vocabulary. Third, the guarantee is syntactic: a grammatical scenario can be wrong. Fourth, the method depends on the implementation of the provider, whose engine and subset of Lark may change; the replication package therefore contains the raw outputs of all the calls.

\subsection{Instantiation on LSAWfP}\label{sec:inst-lsawfp}
\noindent\textbf{(C1)} The vocabulary is the header of an LSAWfP specification: its actors, its tasks with the actor in charge of each of them, its restructuring symbols and the view of each actor. The scenarios are the representative artifacts of the process (sec. \ref{sec:bg-lsawfp}), written with the grammar
\[
\begin{array}{rcl}
node & ::= & X \mid X\,\texttt{(}node\texttt{)} \mid X\,\texttt{(;}\ node\texttt{,}\ \ldots\texttt{,}\ node\texttt{)}\\
& \mid & X\,\texttt{(||}\ node\texttt{,}\ \ldots\texttt{,}\ node\texttt{)}
\end{array}
\]
in which $X$ ranges over $\mathcal{T}\cup\mathcal{T}_{Struc}$, and \texttt{;} and \texttt{||} are the textual forms of the annotations $\fatsemi$ and $\parallel$.

\noindent\textbf{(C2)} The synthesiser is the extraction of the GMWf of the LSAWfP methodology: every hierarchical decomposition of an artifact gives a production (sequential or parallel according to its annotation), every leaf that does not repeat an ancestor gives an $\varepsilon$-production, the roots are the axioms, and a leaf that repeats an ancestor (an iteration) gives no production.
\begin{proposition}\label{prop:lsawfp}
For every non-empty set of artifacts $Sc$ over the vocabulary $\Sigma$: (i) the GMWf $\sigma(Sc)$ references only declared symbols, every symbol that appears in $Sc$ has at least one production and is reachable from an axiom, and no production mixes sequential and parallel annotations (P4); (ii) every artifact of $Sc$ conforms to $\sigma(Sc)$ (P2); (iii) every production of $\sigma(Sc)$ is a decomposition observed in $Sc$ (P3); (iv) $\sigma$ does not depend on the order of the artifacts (P1) and $\sigma(Sc)\subseteq\sigma(Sc')$ when $Sc\subseteq Sc'$ (P5).
\end{proposition}
\begin{proof}[Sketch of proof]
(i) The symbols of $Sc$ are declared by the specialisation of the grammar. Every occurrence of a symbol in an artifact is either an internal node, which gives a production, or a leaf, which gives an $\varepsilon$-production unless it repeats an ancestor, in which case the same symbol is an internal node higher in the same artifact. Every node is a descendant of a root, which is an axiom. The annotation is attached to a decomposition, so that every production carries a single annotation. (ii) Every decomposition of an artifact is a production, every leaf that does not repeat an ancestor is closed by an $\varepsilon$-production, and a leaf that repeats an ancestor is a bud, which a prefix of a derivation tree may contain. (iii) and (iv) The set of productions is the union, over the artifacts, of the decompositions that they contain, which is a set operation.
\end{proof}
The rules that remain to be checked at stage 3 are those that concern the symbols that appear in no artifact, the productivity of the symbols (an iteration without exit) and the coherence of the views. The constraints are of two kinds. The first are a subset of Declare \cite{pesic2007declare} (\textit{init}, \textit{mandatory}, \textit{precedence}, \textit{response}, \textit{exclusive}), which every trace of the model must satisfy; the witness of a violation is the shortest trace of the model that violates the constraint. The second state possibilities: \textit{parallel}~$a\,b$ (some trace executes $a$ before $b$ and some trace $b$ before $a$) and \textit{iterate}~$a$ ($a$ lies on an iteration: some trace executes $a$ between two occurrences of the same task); the witness of a violation is the shortest trace that imposes the order, or the statement that no iteration goes through $a$. The definition of \textit{iterate} follows the bounded semantics, in which every iteration is unfolded once: the entry of a loop then occurs twice in a trace, but the other tasks of its body occur only once. All of them are decided on the bounded trace set of the model.

\noindent\textbf{Limits.} The GMWf combines the productions observed in different artifacts, so that it may generate artifacts that no scenario shows: this is the generalisation that the formalism imposes, and the reason why the semantic comparison is made on traces. The views and the accreditations of the actors are not synthesised: they are declared with the vocabulary. The data of the tasks, which LSAWfP attaches to the nodes of the artifacts, are out of the scope of this work.

\subsection{Instantiation on Class Diagrams}\label{sec:inst-classes}
\noindent\textbf{(C1)} The vocabulary is the list of the classes, with the specialisations stated in the text. The scenarios are small object diagrams: objects of declared classes with attribute values (quoted strings and dates, numbers, Booleans, and upper-case literals for values taken from a fixed list), and named links between objects.

\noindent\textbf{(C2)} The synthesiser follows example-driven meta-modelling \cite{lopezfernandez2015example}: the type of an attribute is inferred from its values, an enumeration is created for each attribute that receives literals, an association is created for each link name and pair of classes, and the multiplicity of each end is inferred from the number of links observed per object (lower bound $0$ or $1$, upper bound $1$ or $*$); an association observed both on a class and on one of its subclasses is attached to the superclass, and the attributes inherited from a superclass are not repeated in the subclasses. The conflicts are the attributes that receive values of incompatible types and the links that refer to objects that are not defined. \begin{proposition}\label{prop:classes}
For every set of examples $Sc$ over $\Sigma$ without conflict: (i) every class, attribute type and association end of $\sigma(Sc)$ is declared or inferred, so that the references of the diagram are closed (P4); (ii) every example of $Sc$ is an instance of $\sigma(Sc)$ (P2); (iii) every attribute, enumeration literal and association of $\sigma(Sc)$ comes from a slot, a value or a link of $Sc$, and each multiplicity is the tightest of $0..1$, $1$, $0..*$, $1..*$ that admits the numbers of links observed (P3); (iv) $\sigma$ does not depend on the order of the examples (P1), and adding examples can only add elements, widen types ($Integer$ to $Real$) and multiplicities, or move an attribute or an association to a superclass (P5).
\end{proposition}
\begin{proof}[Sketch of proof]
(i) Classes are declared, attribute types are primitive or enumerations created by the synthesiser, and a link whose objects are not defined is reported as a conflict. (ii) and (iii) Each attribute receives the type of all its values, each enumeration contains all the literals used, and the bounds of a multiplicity are the minimum and the maximum, over the objects of the class, of the number of links observed, rounded to $1$ or $*$. (iv) Minima, maxima and unions do not depend on the order, and can only decrease (lower bounds) or increase (upper bounds, sets of elements) when examples are added; the only rearrangement is the attachment of an attribute or an association to a superclass, once it is observed on several of its subclasses.
\end{proof}
The constraints state the attributes, associations, multiplicities (``several'', ``at most one'') and specialisations explicitly stated by the text; the witness of a missing association, for instance, is the link that the examples should contain.

\noindent\textbf{Limits.} Table \ref{tab:examples} shows the price of (P3): a single member with a single loan gives the multiplicity $1$, where the system certainly allows several loans; the lower bound is $1$ as soon as no example shows an object without the link. Specialisations are not inferred from the examples but declared in the vocabulary; operations, OCL constraints, aggregation and composition are out of the scope of the instantiation, as they are out of the subset of PlantUML of the benchmark.

\subsection{Instantiation on Finite State Machines}\label{sec:inst-fsm}
\noindent\textbf{(C1)} The vocabulary is made of the states, the initial state and the events. The scenarios are \textit{runs} from the initial state, which give the state reached after each event (possibly guarded), and \textit{refusals}, which state that an event has no effect in a state.

\noindent\textbf{(C2)} The synthesiser takes the union of the steps of the runs. Two runs that lead, from the same state, by the same event and guard, to different states, or a run that contradicts a refusal, are reported as a conflict, the two scenarios being given as witnesses; the synthesised machine is therefore deterministic for each pair of a state and a guarded event, and all its states except the unvisited ones are reachable. The constraints state the effect of an event in a state (\textit{step}, \textit{stay}, \textit{never}) and the reachability of a state; the witness of a violated \textit{step} constraint is the shortest run of the machine to the source state, followed by the expected step.

\begin{proposition}\label{prop:fsm}
For every set of runs and refusals $Sc$ over $\Sigma$ without conflict: (i) $\sigma(Sc)$ is deterministic for each pair of a state and a guarded event, references only declared states and events, and every visited state is reachable from the initial state (P4); (ii) every run of $Sc$ is a run of $\sigma(Sc)$ and no refused event has an effect in its state (P2); (iii) every transition of $\sigma(Sc)$ is a step of a run of $Sc$ (P3); (iv) $\sigma$ does not depend on the order of the scenarios (P1) and is monotonic (P5).
\end{proposition}
\begin{proof}[Sketch of proof]
The transitions are the union of the steps of the runs; a run starts in the initial state, so that every state that it visits is reachable; two steps with the same source, event and guard and different targets, or a step that contradicts a refusal, are conflicts, which are excluded by hypothesis. The union of sets does not depend on the order and grows with $Sc$.
\end{proof}
\noindent\textbf{Limits.} When conflicts exist, the synthesiser keeps the first of the conflicting steps and reports the conflict, so that (P1) only holds once the conflict is repaired. Guards are compared as texts: two guards that overlap without being identical (\texttt{attempts < 3} and \texttt{attempts <= 2}) are not detected, and the determinism of (i) is syntactic. The synthesiser does not merge states nor create loops that no run shows. Hierarchical states, actions and timers are out of the scope of the instantiation.

\noindent\textbf{Example.} Let's consider the turnstile used as worked example in the instructions, simplified: ``a coin unlocks the locked turnstile; pushing the unlocked turnstile lets one person through and locks it again; pushing a locked turnstile has no effect''. The LLM first declares the states \texttt{Locked} (initial) and \texttt{Unlocked} and the events \texttt{coin} and \texttt{push}, then writes, under the grammar specialised to these names, the run \texttt{Locked -coin-> Unlocked} and the refusal \texttt{refuse Locked push}. The synthesiser returns a machine with a single transition. Among the constraints extracted from the description is \texttt{step Unlocked push Locked}, which this machine violates; the checker reports it with the witness \texttt{Locked -coin-> Unlocked -push-> Locked} (the shortest run to \texttt{Unlocked}, followed by the expected step), and the LLM adds this run to its scenarios. The repaired machine has the two transitions stated by the description, and an expert can judge it on one run and one refusal.

\begin{table}[ht!]
	\centering
	\caption{For each language, an excerpt of scenarios written by the LLM under the specialised grammar, and the fragment of model that the synthesiser derives from it.}
	\label{tab:examples}
	\footnotesize
	\begin{tabular}{p{0.15\textwidth}p{0.4\textwidth}p{0.35\textwidth}}
		\toprule
		Language & Scenarios & Synthesised fragment \\
		\midrule
		LSAWfP & \texttt{A(; B, D)} and \texttt{A(; C(F), D)} (two representative artifacts of the running example, simplified) & $A\rightarrow B\fatsemi D$, $A\rightarrow C\fatsemi D$, $C\rightarrow F$, $B\rightarrow\varepsilon$, $D\rightarrow\varepsilon$, $F\rightarrow\varepsilon$; axiom $A$ (an exclusive choice between the rejection $B$ and the review $C$) \\
		Class diagrams & \texttt{object b1 : Book \{ title = "Dune"; year = 1965 \}}, two objects of \texttt{Copy} with a \texttt{status} \texttt{AVAILABLE} or \texttt{ON\_LOAN}, \texttt{link b1 copies c1}, \texttt{link b1 copies c2}, one member with one loan & \texttt{Book} \{\texttt{title: String}, \texttt{year: Integer}\}, enumeration \texttt{Status}, association \texttt{copies} \texttt{Book "1" -- "1..*" Copy}, association \texttt{loans} \texttt{Member "1" -- "1" Loan} \\
		State machines & \texttt{run Locked -coin-> Unlocked -push-> Locked}, \texttt{refuse Locked push} & transitions $Locked\xrightarrow{coin}Unlocked$, $Unlocked\xrightarrow{push}Locked$; no transition for $push$ in $Locked$ \\
		\bottomrule
	\end{tabular}
\end{table}

\subsection{Design of the Checks and of the Repair}\label{sec:repair-design}
\noindent\textbf{What is checked.} Three kinds of diagnostics can be produced: the conflicts of the synthesis (stage 2), the static rules of $\mathcal{L}$ that the synthesiser does not guarantee (for LSAWfP, the productivity of the symbols, the repetition of a child in a production and the coherence of the views; for class diagrams, the declared classes of which no example contains an object; for state machines, the reachability of the declared states), and the violated constraints (stage 3). Each diagnostic is a short sentence followed by a witness written in the scenario syntax. The repair prompt contains the description, the vocabulary, the current scenarios and the list of the diagnostics; the LLM returns a complete new set of scenarios, under the same grammar.

\noindent\textbf{Why witnesses.} A diagnostic stated on the model (``production $B\rightarrow C$ is missing'') would require the LLM to translate it back into scenarios; a witness states the same fact in the terms in which the LLM writes. This choice follows the counterexample-guided loops of program synthesis, in which a verifier returns a concrete counterexample to the generator \cite{tihanyi2024esbmcai}, with one difference: the counterexample is not a proof of error, since the constraints come from an LLM.

\noindent\textbf{Quality of the constraints.} The constraints are extracted by the same LLM as the scenarios, from the same description, so that their errors may be correlated with those of the scenarios. On the processes, where the references allow it, we measured the proportion of the constraints extracted in the runs of SGMS that hold on the reference, once their tasks are aligned with those of the reference: $98\%$ of 3\,943 constraints for the administrative processes and $91\%$ of 4\,008 for those of Kourani et al. (756 other constraints of this benchmark name tasks that have no counterpart in the reference). A violated constraint is therefore most often a real problem, but not always: this is why the LLM is asked to correct only the problems it considers real, and why the run returns its best candidate rather than its last one.

\noindent\textbf{Termination and convergence.} The loop is bounded by $R=3$ rounds. In the campaign, the best candidate of SGMS has no remaining diagnostic in $60\%$ (Kourani et al.) to $89\%$ (domain models) of the runs, against $63\%$ to $92\%$ for the repair of the model ($DR$): the repair of scenarios does not converge more often than the repair of models. Of the 511 diagnostics that remain in the best candidates of SGMS, $68\%$ are violated constraints, $30\%$ static problems (in LSAWfP, symbols without production, unreachable or unproductive) and $2\%$ conflicts; we did not analyse, case by case, whether the LLM left a constraint violated because it judged it wrong or because it did not manage to satisfy it.

\noindent\textbf{Alternatives.} The repair could be made on the model rather than on the scenarios: it is the condition $DR$, which uses the same constraints, the same bound and the same choice of the best candidate, and which isolates the effect of the scenarios. The checks could be delegated to a model checker or an SMT solver, which would prove properties instead of testing them on bounded traces, at the cost of a formalisation of each language that the recipe does not require. The constraints could be validated by the expert before being used, which would remove their errors but add a step of validation. Finally, several sets of scenarios could be generated and reconciled by vote, which multiplies the cost. We leave these variants to future work; the ablations $SG{-}B$ and $SG{-}R$ measure what the constraints and the repair bring in their present form.

\subsection{Implementation}\label{sec:implementation}
SGMS is implemented in Python. The grammars, written as described in section \ref{sec:constraining}, are checked offline with LLGuidance \cite{llguidance2025}, the engine used by the provider. Each instantiation is a plug-in that implements the three components of the recipe; the method itself, the baselines and the evaluation are written once for the three languages. The instructions given to the LLM in every condition, the grammars and the worked examples are part of the replication package.

%% file: sections/study-design.tex
\section{Design of the Study}\label{sec:Design}
The study is a controlled experiment in which the factors are the generation condition, the benchmark (and thus the modelling language), the setting (open or closed vocabulary) and the LLM; the experimental units are the descriptions of the benchmarks. Its design follows the guidelines for the evaluation of randomised algorithms in software engineering \cite{arcuri2011practical}: the generation being stochastic, each configuration is repeated and the results are analysed with non-parametric tests and effect sizes.

\subsection*{Research goal and questions}
The goal of the study is to determine whether letting the LLM write scenarios, rather than models, improves the quality of the generated models, and at what cost. We address four research questions.
\begin{enumerate}
	\item[\textbf{RQ1}] \textit{How do the models obtained with SGMS compare with those written directly by the LLM, and with those discovered from generated traces?} We compare SGMS with direct generation without constraint ($U$), under the generic grammar of the language ($G$) and under a specialised grammar with validation and repair of the model ($DR$), and, for processes, with the discovery of a model, by the Inductive Miner \cite{leemans2013discovering}, from traces written by the LLM ($TR$).
	\item[\textbf{RQ2}] \textit{What is the contribution of each stage of SGMS?} We remove the behavioural constraints ($SG{-}B$), the constraints and the repair together ($SG{-}R$), and the grammar of the scenarios ($SG{-}G$); the effect of the repair alone is read as the difference between $SG{-}B$ and $SG{-}R$.
	\item[\textbf{RQ3}] \textit{What is the cost of SGMS?} We measure the number of calls, of repair rounds and of tokens, and the latency.
	\item[\textbf{RQ4}] \textit{Is it easier for an expert to detect the errors of a generated model in its scenarios than in the model itself?} We answer this question with a simulated expert (sec. \ref{sec:oracle}).
\end{enumerate}

\subsection*{Benchmarks}
Four benchmarks are used (tab. \ref{tab:benchmarks}). For processes, we reuse the twenty process descriptions of Kourani et al. \cite{kourani2025evaluating} (long version), whose reference behaviour is given as a log with one trace per variant, every loop being unfolded once; and we add twelve administrative processes in which, unlike the previous ones, the views of the actors are stated, with reference LSAWfP specifications. For domain models, we reuse the forty-five descriptions and reference class diagrams distributed by Calamo et al. \cite{calamo2025assessing}. For state machines, we reuse the twenty systems of FSM-Bench-20 \cite{andres2026fsmbench}, whose requirements are numbered and explicit, but which are distributed without reference machines; we have written them for this study, following the protocol of the benchmark (every transition traced to a requirement, every requirement covered, deterministic guards, reachable states), and added for each system the forbidden behaviours stated by the requirements (event sequences that must not lead to a given state).

\begin{table}[ht!]
	\centering
	\caption{Benchmarks of the study (means over the items; the administrative processes also have 4.1 actors with views on average).}
	\label{tab:benchmarks}
	\small
	\resizebox{\textwidth}{!}{%
	\begin{tabular}{llrrrr}
		\toprule
		Benchmark & Language & Items & Words & Elements & Relations / behaviour \\
		\midrule
		Kourani et al. \cite{kourani2025evaluating} & LSAWfP & 20 & 115.7 & 13.0 activities & 345 traces \\
		Administrative processes & LSAWfP & 12 & 163.4 & 9.5 tasks & 4.8 traces \\
		Calamo et al. \cite{calamo2025assessing} & class diagrams & 45 & 310.9 & 9.6 classes & 11.8 relations \\
		FSM-Bench-20 \cite{andres2026fsmbench} & state machines & 20 & 251.9 & 5.3 states & 12.3 transitions \\
		\bottomrule
	\end{tabular}}
\end{table}

Two settings are considered. In the \textit{open} setting, the LLM receives the description only and declares the vocabulary itself. In the \textit{closed} setting, available for the benchmarks whose references have identifiers (administrative processes and state machines), it receives the vocabulary of the reference, which isolates the modelling of the behaviour from the identification of the elements.

\subsection*{Conditions}
The eight conditions of table \ref{tab:conditions} are compared. All the conditions of a language share the same worked example (a system that belongs to none of the benchmarks) and the same instructions about the language; they differ in what the LLM is asked to write (the model or scenarios), in the decoding constraint and in the presence of repair rounds ($R=3$).

\begin{table}[ht!]
	\centering
	\caption{Experimental conditions.}
	\label{tab:conditions}
	\small
	\resizebox{\textwidth}{!}{%
	\begin{tabular}{llllll}
		\toprule
		Condition & The LLM writes & Grammar & Constraints & Repair & Role \\
		\midrule
		$SG$ & scenarios & specialised & yes & scenarios & SGMS \\
		$SG{-}B$ & scenarios & specialised & no & scenarios & without stage 3 \\
		$SG{-}R$ & scenarios & specialised & no & no & without stages 3 and 4 \\
		$SG{-}G$ & scenarios & none & yes & scenarios & without grammar \\
		$U$ & model & none & no & no & direct generation \\
		$G$ & model & generic & no & no & grammar masking \cite{netz2024grammar} \\
		$DR$ & model & specialised & yes & model & validation and repair \cite{ma2025metamodel} \\
		$TR$ & traces & specialised & no & no & discovery (processes only) \\
		\bottomrule
	\end{tabular}}
\end{table}

\subsection*{Models}
The experiment is carried out on models of OpenAI accessed through the Responses API, one of the few commercial APIs that accept context-free grammars as output constraints at the time of the study.
Two LLMs are used, \texttt{gpt-6.1-terra} (M1) and \texttt{gpt-6.2-sol} (M2), both with a low reasoning effort and at most 16\,000 output tokens per call; the campaign was run on 1 December 2026.
The campaign was billed US\$75.76 by the provider (US\$23.78 for M1 and US\$51.98 for M2), for 16\,550 requests and 28.0 million tokens; the calls shared by several conditions (for instance, the first calls of SGMS and of its ablations, which receive the same prompts) were sent once and reused from a cache.
Each configuration (model, benchmark, setting, condition, item) is executed five times; the repetitions are independent calls.

\subsection*{Development items}
The instructions given to the LLM in all conditions were set on a development set made of the first five items of each benchmark, with one model and one repetition. These items are executed in the campaign like the others, but they are left out of the confirmatory analysis and only reported in a sensitivity analysis.

\subsection*{Metrics}
The generated models are evaluated at three levels: \textit{syntactic} (the final output is a model of the language; before parsing, the layout of every answer is normalised in the same way for all conditions: code fences, blank lines, indentation where it carries no meaning, and list sections written one element per line), \textit{static} (the model satisfies the static rules of its language) and \textit{semantic}. For the semantic level, the names of the generated model are first aligned with those of the reference by an optimal one-to-one assignment on the similarity of their labels (cosine similarity of character n-grams); in the closed setting, the alignment is the identity. We then compute:
\begin{itemize}
	\item for processes, the F1-score of the tasks, the precision, recall and F1-score of the trace set of the model (every loop unfolded once) with respect to the reference traces, the proportion of pairs of activities whose behavioural relation (sequence, exclusion, interleaving) is preserved \cite{weidlich2011efficient} and, for the administrative processes, the accuracy of the actors and the Jaccard index of the views;
	\item for domain models, the F1-scores of the classes, of the attributes and of the relations (associations and specialisations, as unordered pairs of classes), and the accuracy of the upper bounds of the multiplicities on the matched associations;
	\item for state machines, the F1-scores of the states, of the transitions and of the labelled runs of length at most four, and the proportion of the forbidden behaviours of the reference that the generated machine respects.
\end{itemize}
The semantic scores are reported end-to-end: a run whose final output is not a model of the language scores 0, so that a condition cannot improve its scores by failing on the difficult items. The cost is measured by the number of calls and of repair rounds, the input, output and reasoning tokens of all the calls of a run and the latency.

\subsection*{Simulated expert}\label{sec:oracle}
RQ4 cannot be answered without participants, whom we could not involve in this study. We therefore simulate the expert by the reference model, as the oracle of active automata learning answers the queries of the learner \cite{vazquezchanlatte2024lstarlm}. For each generated model, two validation modes are compared. In the \textit{model review}, the expert inspects the elements of the model (productions, transitions); an element is wrong when it has no counterpart in the reference. In the \textit{scenario review}, the expert inspects the representative scenarios of the model (its representative artifacts, or one run per transition); a scenario is wrong when the behaviour it shows is not a behaviour of the reference. The simulation concerns the processes and the state machines; for the domain models, the scenarios (object diagrams) would be judged on the same elements as the model, and the two modes cannot be distinguished. For the processes of Kourani et al., whose reference is a set of traces rather than a model, only the review of scenarios can be simulated. For each mode, we report the number of units to inspect, their mean size and the proportion of wrong units; a mode detects the errors of a model that is not equivalent to its reference when at least one of its units is wrong, and it raises a false alarm on a model equivalent to its reference when one of its units is nevertheless reported as wrong.

\subsection*{Analysis procedure}
The item is the unit of analysis: for each model, benchmark and setting, the scores of the five repetitions are averaged per item. The conditions are compared with the Friedman test; SGMS is then compared with each other condition with paired Wilcoxon signed-rank tests, whose $p$-values are adjusted with the Holm procedure within each family of comparisons (one outcome, one LLM, one benchmark and one setting), and the size of the differences is measured with Cliff's $\delta$, interpreted with the thresholds of Romano et al. \cite{romano2006appropriate}. The significance level is $\alpha=0.05$. The raw outputs of all the calls are stored, so that the analysis can be reproduced without new calls.

%% file: sections/results.tex
\section{Results}\label{sec:Results}
The campaign comprises 9\,470 runs (23\,630 calls and $38.4$ million tokens); 7\,220 of them concern the 77 items that remain once the development items are set aside, and are the subject of this section. The two LLMs are denoted M1 and M2 (sec. \ref{sec:Design}). Unless otherwise stated, the semantic scores are end-to-end: a run whose output is not a model of the language scores 0. The analysis that includes the development items (sensitivity analysis) leads to the same conclusions; the only additional significant differences are in favour of SGMS, against $SG{-}G$ on the open state machines with M2 (small effect) and against $SG{-}R$ on the relations of the domain models with M2 (negligible effect).

\subsection{RQ1: SGMS against Direct Generation and Discovery}\label{sec:rq1}
Table \ref{tab:validity} gives the proportion of runs whose final output is a model of the language, and the proportion of runs whose model satisfies the static rules of its language. Since the scenarios are written under a grammar and the model is produced by the synthesiser, SGMS always yields a model: its syntactic validity is $1.00$ on the four benchmarks, as for $G$, $DR$ and $TR$. The unconstrained generation ($U$) is the only direct condition that fails at this level, and it fails often: only 40\% of its state machines and 54\% of its class diagrams can be parsed, mostly because the LLM goes out of the subset of the notation that the instructions define (guards written with conjunctions, constraints added to the associations, comments, etc.). As for the static rules, they are satisfied by all the models of SGMS for domain models and state machines, but by 86\% and 91\% of them only for processes, against 92\% to 100\% for $G$ and $DR$. The gap is largest with M2 on the processes of Kourani et al., where 73\% of the models of SGMS satisfy the static rules, against 91\% for $DR$ and 92\% for $G$ (a significant and large difference); with M1, the proportion is 99\%. The models concerned violate rules that the synthesis of a grammatical model of workflow does not guarantee by construction (the productivity of the symbols, the coherence of the views), and that three rounds of repair do not always restore.

\input{tables/validity}

Table \ref{tab:quality} gives the main semantic score of each benchmark, and table \ref{tab:quality2} a secondary one. On the main score, the Friedman test rejects the hypothesis that all the conditions are equivalent for the state machines and the domain models, with both LLMs ($p<0.01$), and for the processes of Kourani et al. with M1 ($p=0.050$); it does not reject it for these processes with M2, nor for the administrative processes. Three observations can be made.

\noindent (1) \textit{SGMS is clearly better than the unconstrained generation.} The difference is significant and large on the state machines, for both LLMs and both settings (for instance, $0.91$ against $0.50$ for the runs of M1 in the closed setting, Cliff's $\delta=0.62$), and on the domain models ($0.47$ against $0.12$ for the relations with M2, $\delta=0.82$; $0.49$ against $0.34$ with M1, $\delta=0.35$, a medium effect). It is mostly a consequence of the syntactic failures of $U$: when only the models that can be parsed are considered, the scores of $U$ are close to those of the other conditions.

\noindent (2) \textit{SGMS reaches the quality of the best direct generations, but does not exceed it.} Against the generation under the generic grammar ($G$) and the generation with validation and repair ($DR$), no difference on the main scores is significant, except one in favour of $DR$ on the relations of the domain models with M2, whose size is negligible ($0.47$ against $0.48$, $\delta=-0.05$). On the secondary scores, two differences are in favour of the direct generation: the multiplicities of the domain models, with M1 ($0.82$ for SGMS, against $0.89$ for $DR$ and $0.88$ for $G$, medium and small effects), and the behavioural relations of the processes of Kourani et al., with M1 against $G$ ($0.65$ against $0.75$, small effect). Both come from the same source, the inference from examples: an upper bound of multiplicity is inferred as $1$ when no example links an object to several others, and two tasks are only considered as interleaved when the scenarios show both orders.

\noindent (3) \textit{The discovery from generated traces does as well as SGMS on the processes of Kourani et al., and less well on the administrative processes.} On the first benchmark, $TR$ and SGMS have almost the same scores ($0.40$ for both with M1, $0.33$ and $0.34$ with M2); on the second, $TR$ stays between $0.83$ and $0.85$, against $0.94$ to $0.98$ for SGMS, without the difference being significant on seven items. The process trees found by the Inductive Miner generalise the traces (they admit behaviours that no trace shows), which lowers their precision on processes whose behaviour is small.

Note finally that the processes of Kourani et al. remain difficult for all the conditions: no main score exceeds $0.40$, and the recall of the trace sets of the models that can be parsed is between $0.31$ and $0.36$ whatever the condition, because the references contain many interleavings (345 traces per process on average) that the descriptions do not state explicitly.

\input{tables/quality}
\input{tables/quality2}

\subsection{RQ2: Contribution of the Stages}\label{sec:rq2}
The ablations are in the columns $SG{-}B$, $SG{-}R$ and $SG{-}G$ of tables \ref{tab:validity}, \ref{tab:quality} and \ref{tab:quality2}.

\noindent\textit{The grammar of the scenarios} is the stage whose absence costs the most, but only with M2. Without it, 15\% of the scenarios of the processes of Kourani et al., 18\% of those of the domain models and 9\% of those of the state machines cannot be parsed, and almost all these failures are those of M2 (for instance, 69\% of its sets of examples of domain models can be parsed, against 97\% for M1). With M2, SGMS is then significantly better than $SG{-}G$ on the domain models (relations: $0.47$ against $0.31$, $\delta=0.41$; classes: $0.73$ against $0.51$, $\delta=0.48$) and on the closed state machines ($0.91$ against $0.79$, $\delta=0.25$). With M1, which follows the notation of the scenarios well, the absence of the grammar has a single significant effect, of negligible size (on the relations of the domain models, $0.49$ against $0.46$), and $SG{-}G$ even obtains the best mean of several rows of table \ref{tab:quality}.

\noindent\textit{The repair}, whose effect alone is read by comparing $SG{-}B$ with $SG{-}R$, mainly improves the static validity of the models: without it, only 49\% of the process models of Kourani et al. and 69\% of the administrative ones satisfy the static rules, against 86\% and 91\% with it (table \ref{tab:validity}). Its effect on the semantic scores is almost nil: on the main scores, $SG{-}B$ and $SG{-}R$ differ by at most $0.04$ (table \ref{tab:quality}); this comparison is descriptive, since the tests compare SGMS with each other condition.

\noindent\textit{The behavioural constraints} (stage 3) have no measurable effect on the main scores: SGMS and $SG{-}B$ differ by at most $0.06$, and never significantly. Their only significant contribution concerns the multiplicities of the domain models, for both LLMs, and its size is negligible ($0.82$ against $0.79$ with M1, $0.87$ against $0.85$ with M2). Yet the extraction produces between 18 and 37 constraints per description, and SGMS repairs its scenarios at least once in 46\% (state machines) to 90\% (domain models) of its runs: the diagnostics are numerous, but the corrections they lead to rarely change the behaviour of the synthesised model in a way that brings it closer to the reference.

\subsection{RQ3: Cost}\label{sec:rq3}
Table \ref{tab:cost} gives the median cost of a run. SGMS needs three to five calls (the vocabulary, the constraints, the scenarios and, when needed, the repairs), between $3.9$ and $9.2$ thousand tokens, and between 9 and 34 seconds. Its number of calls is that of $DR$, which also extracts the constraints and repairs; it consumes up to $1.7$ times as many tokens as $DR$, because the scenarios are longer than the model they generate (in particular the sets of examples of the domain models, which repeat the attributes of every object), and two to seven times as many as the single call of $G$. Without the constraints ($SG{-}B$), the number of tokens of SGMS decreases by a third to two thirds, for the small effects reported above. In monetary terms, the whole campaign cost US\$75.76, i.e. less than one cent per run on average (US\$0.005 with M1 and US\$0.011 with M2), so that the cost of SGMS is not an obstacle to its use in a modelling tool.

\input{tables/cost}

\subsection{RQ4: Review of Scenarios against Review of Models}\label{sec:rq4}
Table \ref{tab:oracle} gives the results of the simulated expert, all conditions pooled. It concerns the two languages with a behaviour: for the domain models, the scenarios (object diagrams) would be judged on the same elements as the model itself (classes, attributes and links), and the two modes cannot be distinguished. For the processes of Kourani et al., whose reference is a set of traces and not a model, only the review of scenarios can be simulated.

On the administrative processes, the two modes differ clearly. The review of the model asks the expert to inspect about twelve productions of about two symbols each; it detects 94\% of the models that are not equivalent to their reference, but it also reports a wrong element in 64\% of the models that are equivalent to it, because a production can differ from those of the reference (another decomposition, other structuring symbols) without the behaviour being different. The review of scenarios asks the expert to inspect three representative artifacts of about seven tasks; it detects 88\% of the non-equivalent models and never reports an error in an equivalent one. In other words, a scenario is wrong only when the behaviour is wrong, whereas an element of the model can be wrong only in form.

On the state machines, the representative scenarios are the runs that cover the transitions, one per transition: the two modes then inspect the same number of units and detect the same models (80\% of the non-equivalent ones); the scenarios are only longer ($2.4$ steps against one transition). On the processes of Kourani et al., where no generated model is equivalent to its reference, the review of about twelve scenarios detects 93\% of them.

\input{tables/oracle}

%% file: tables/validity.tex
\begin{table}[ht!]
	\centering
	\caption{Syntactic and static validity of the final outputs: proportion of runs whose output is a model of the language / proportion of runs whose model satisfies the static rules (both LLMs and settings pooled).}
	\label{tab:validity}
	\footnotesize
	\begin{tabular}{lcccc}
		\toprule
		Condition & Kourani et al. & Administrative & Calamo et al. & FSM-Bench-20 \\
		\midrule
		$SG$ & 1.00 / 0.86 & 1.00 / 0.91 & 1.00 / 1.00 & 1.00 / 1.00 \\
		$SG{-}B$ & 1.00 / 0.86 & 1.00 / 0.91 & 1.00 / 1.00 & 1.00 / 1.00 \\
		$SG{-}R$ & 1.00 / 0.49 & 1.00 / 0.69 & 1.00 / 0.99 & 1.00 / 0.99 \\
		$SG{-}G$ & 0.85 / 0.63 & 0.96 / 0.84 & 0.82 / 0.82 & 0.91 / 0.90 \\
		$U$ & 0.76 / 0.72 & 0.96 / 0.95 & 0.54 / 0.52 & 0.40 / 0.40 \\
		$G$ & 1.00 / 0.95 & 1.00 / 0.99 & 1.00 / 1.00 & 1.00 / 0.99 \\
		$DR$ & 1.00 / 0.92 & 1.00 / 1.00 & 1.00 / 1.00 & 1.00 / 1.00 \\
		$TR$ & 1.00 / 0.95 & 1.00 / 1.00 & -- & -- \\
		\bottomrule
	\end{tabular}
\end{table}

%% file: tables/quality.tex
\begin{table}[ht!]
	\centering
	\caption{Main semantic score per benchmark, end-to-end (a run without a model scores 0): F1-score of the trace set for processes, of the relations for domain models and of the runs for state machines. Means over the items (five repetitions each); $^{+}$ and $^{-}$: SGMS significantly better or worse than the condition (Wilcoxon, Holm, $\alpha=0.05$); in bold, the best mean of the row.}
	\label{tab:quality}
	\footnotesize
	\setlength{\tabcolsep}{3.5pt}
	\resizebox{\textwidth}{!}{%
	\begin{tabular}{lllrrrrrrrr}
		\toprule
		Benchmark & LLM & Setting & $SG$ & $SG{-}B$ & $SG{-}R$ & $SG{-}G$ & $U$ & $G$ & $DR$ & $TR$ \\
		\midrule
		Kourani et al. & M1 & open & \textbf{0.40} & 0.37 & 0.37 & 0.34 & 0.30 & 0.37 & 0.40 & \textbf{0.40} \\
		Kourani et al. & M2 & open & 0.34 & 0.33 & 0.33 & 0.30 & 0.28 & 0.35 & \textbf{0.38} & 0.33 \\
		\midrule
		Administrative & M1 & closed & 0.94 & 0.88 & 0.88 & \textbf{0.97} & \textbf{0.97} & 0.96 & \textbf{0.97} & 0.84 \\
		Administrative & M1 & open & 0.96 & 0.93 & 0.92 & \textbf{1.00} & 0.89 & 0.99 & 0.96 & 0.83 \\
		Administrative & M2 & closed & \textbf{0.98} & 0.96 & 0.96 & 0.95 & 0.93 & 0.94 & 0.96 & 0.85 \\
		Administrative & M2 & open & 0.94 & 0.93 & 0.89 & 0.70 & 0.83 & 0.93 & \textbf{0.98} & 0.85 \\
		\midrule
		Calamo et al. & M1 & open & \textbf{0.49} & 0.44 & 0.44 & 0.46$^{+}$ & 0.34$^{+}$ & \textbf{0.49} & \textbf{0.49} & -- \\
		Calamo et al. & M2 & open & 0.47 & 0.43 & 0.43 & 0.31$^{+}$ & 0.12$^{+}$ & 0.47 & \textbf{0.48$^{-}$} & -- \\
		\midrule
		FSM-Bench-20 & M1 & closed & 0.91 & 0.91 & 0.91 & \textbf{0.92} & 0.50$^{+}$ & 0.89 & 0.90 & -- \\
		FSM-Bench-20 & M1 & open & 0.77 & \textbf{0.77} & \textbf{0.77} & \textbf{0.77} & 0.36$^{+}$ & 0.70 & 0.71 & -- \\
		FSM-Bench-20 & M2 & closed & \textbf{0.91} & \textbf{0.90} & \textbf{0.90} & 0.79$^{+}$ & 0.26$^{+}$ & 0.86 & 0.89 & -- \\
		FSM-Bench-20 & M2 & open & 0.66 & 0.66 & 0.66 & 0.52 & 0.15$^{+}$ & \textbf{0.67} & 0.65 & -- \\
		\bottomrule
	\end{tabular}}
\end{table}

%% file: tables/quality2.tex
\begin{table}[ht!]
	\centering
	\caption{Secondary semantic score, end-to-end: preserved behavioural relations for processes, F1-score of the classes for domain models and of the transitions for state machines (same conventions as table \ref{tab:quality}).}
	\label{tab:quality2}
	\footnotesize
	\setlength{\tabcolsep}{3.5pt}
	\resizebox{\textwidth}{!}{%
	\begin{tabular}{lllrrrrrrrr}
		\toprule
		Benchmark & LLM & Setting & $SG$ & $SG{-}B$ & $SG{-}R$ & $SG{-}G$ & $U$ & $G$ & $DR$ & $TR$ \\
		\midrule
		Kourani et al. & M1 & open & 0.65 & 0.65 & 0.65 & 0.62 & 0.54 & \textbf{0.75$^{-}$} & 0.66 & 0.65 \\
		Kourani et al. & M2 & open & 0.65 & 0.65 & 0.64 & 0.45$^{+}$ & 0.58 & \textbf{0.75} & 0.65 & 0.65 \\
		\midrule
		Administrative & M1 & closed & \textbf{1.00} & 0.98 & 0.98 & \textbf{1.00} & \textbf{1.00} & \textbf{1.00} & \textbf{1.00} & \textbf{1.00} \\
		Administrative & M1 & open & 0.96 & 0.95 & 0.95 & \textbf{0.99} & 0.90 & \textbf{0.99} & 0.96 & 0.96 \\
		Administrative & M2 & closed & \textbf{1.00} & 0.99 & \textbf{0.99} & \textbf{1.00} & \textbf{1.00} & \textbf{1.00} & \textbf{1.00} & \textbf{1.00} \\
		Administrative & M2 & open & \textbf{0.95} & 0.95 & 0.93 & 0.74 & 0.82 & 0.92 & \textbf{0.95} & \textbf{0.95} \\
		\midrule
		Calamo et al. & M1 & open & 0.74 & 0.74 & 0.74 & 0.72 & 0.56$^{+}$ & \textbf{0.75} & 0.74 & -- \\
		Calamo et al. & M2 & open & \textbf{0.73} & \textbf{0.73} & \textbf{0.73} & 0.50$^{+}$ & 0.19$^{+}$ & \textbf{0.73} & \textbf{0.73} & -- \\
		\midrule
		FSM-Bench-20 & M1 & closed & 0.95 & \textbf{0.95} & \textbf{0.95} & \textbf{0.96} & 0.52$^{+}$ & 0.95 & \textbf{0.96} & -- \\
		FSM-Bench-20 & M1 & open & \textbf{0.92} & \textbf{0.92} & \textbf{0.92} & 0.90 & 0.45$^{+}$ & 0.89 & 0.90 & -- \\
		FSM-Bench-20 & M2 & closed & \textbf{0.96} & 0.95 & 0.95 & 0.87 & 0.29$^{+}$ & 0.94 & \textbf{0.95} & -- \\
		FSM-Bench-20 & M2 & open & \textbf{0.88} & 0.87 & 0.87 & 0.66$^{+}$ & 0.22$^{+}$ & 0.86 & 0.86 & -- \\
		\bottomrule
	\end{tabular}}
\end{table}

%% file: tables/cost.tex
\begin{table}[ht!]
	\centering
	\caption{Cost of a run: median number of calls / thousands of tokens (input, output and reasoning) / latency in seconds (both LLMs and settings pooled).}
	\label{tab:cost}
	\footnotesize
	\begin{tabular}{lcccc}
		\toprule
		Condition & Kourani et al. & Administrative & Calamo et al. & FSM-Bench-20 \\
		\midrule
		$SG$ & 5 / 9.1 / 15 & 3 / 4.5 / 9 & 4 / 9.2 / 34 & 3 / 3.9 / 16 \\
		$SG{-}B$ & 3 / 5.1 / 9 & 2 / 3.2 / 5 & 2 / 3.0 / 13 & 2 / 2.2 / 6 \\
		$SG{-}R$ & 2 / 3.3 / 7 & 2 / 2.6 / 3 & 2 / 3.0 / 13 & 2 / 2.1 / 6 \\
		$SG{-}G$ & 5 / 8.1 / 16 & 3 / 3.7 / 9 & 5 / 10.7 / 50 & 4 / 4.6 / 20 \\
		$U$ & 1 / 1.6 / 8 & 1 / 1.5 / 4 & 1 / 1.1 / 9 & 1 / 1.0 / 6 \\
		$G$ & 1 / 1.9 / 6 & 1 / 2.0 / 4 & 1 / 1.4 / 6 & 1 / 1.3 / 5 \\
		$DR$ & 4 / 6.7 / 18 & 3 / 4.4 / 10 & 4 / 5.4 / 17 & 3 / 3.5 / 13 \\
		$TR$ & 2 / 2.3 / 7 & 2 / 1.6 / 4 & -- & -- \\
		\bottomrule
	\end{tabular}
\end{table}

%% file: tables/oracle.tex
\begin{table}[ht!]
	\centering
	\caption{Simulated expert: number and mean size of the units to inspect, proportion of wrong units, proportion of the non-equivalent models in which at least one wrong unit is found (detection) and proportion of the equivalent models in which a unit is nevertheless reported as wrong (false alarm); number of models in parentheses, all conditions pooled.}
	\label{tab:oracle}
	\footnotesize
	\begin{tabular}{llrrrrr}
		\toprule
		Benchmark & Mode & Units & Size & Wrong & Detection & False alarm \\
		\midrule
		Kourani et al. & model review & \multicolumn{5}{c}{not applicable} \\
		Kourani et al. & scenario review & 11.9 & 12.0 & 0.62 & 0.93 (985) & -- (0) \\
		\midrule
		Administrative & model review & 11.9 & 1.9 & 0.27 & 0.94 (215) & 0.64 (754) \\
		Administrative & scenario review & 3.0 & 6.7 & 0.10 & 0.88 (215) & 0.00 (754) \\
		\midrule
		FSM-Bench-20 & model review & 13.6 & 1.0 & 0.08 & 0.80 (1038) & 0.04 (853) \\
		FSM-Bench-20 & scenario review & 13.6 & 2.4 & 0.13 & 0.80 (1038) & 0.04 (853) \\
		\bottomrule
	\end{tabular}
\end{table}

%% file: sections/discussion.tex
\section{Discussion}\label{sec:Discussion}
The results do not support the hypothesis that letting the LLM write scenarios improves, by itself, the quality of the generated models: SGMS is much better than the unconstrained generation, but it only reaches the level of the generation under grammar and of the generation with validation and repair. They do support two other claims, which concern the place of the expert rather than the quality of the first model: SGMS always yields a model of the language, and the scenarios from which this model is synthesised are a better support for its validation than the model itself. We discuss these results in turn.

\noindent\textbf{What the division of labour brings.} Once the output of the LLM is constrained by a grammar, whether it writes the model or scenarios matters little for the quality of the result: the decisions that make a model right or wrong (which tasks exist, which ones are exclusive, which multiplicity a relation has) are the same in both cases, and are taken by the same LLM from the same description. What changes is the form under which these decisions are exposed. In a model, they are spread over abstract elements (productions, transitions, multiplicities) whose meaning depends on the other elements; in a scenario, they appear as a concrete case that can be judged alone. The simulated expert shows the consequence on the administrative processes: three scenarios of about seven tasks are enough to detect almost as many wrong models as twelve productions, and without any false alarm, while two thirds of the correct models would be questioned by a review of their productions. This is precisely the situation that the designers of LSAWfP anticipated when they chose the representative artifacts as the modelling unit \cite{zekeng2020alanguage}: the expert of the domain is asked to recognise executions, not to read a grammar.

\noindent\textbf{When the synthesis is a handicap.} A synthesiser that abstracts examples cannot invent what the examples do not show. This is the source of the two weaknesses of SGMS observed in RQ1: multiplicities inferred too low when no example links an object to several others, and interleavings missed when the scenarios show a single order of the tasks. The generation of the model does not have this limit: the LLM can write a multiplicity \texttt{*} or a parallel composition directly from a sentence of the description. A third weakness, on the static rules, has in part the same origin: an iteration whose exit no artifact shows gives an unproductive symbol. With M2, 27\% of the process models of Kourani et al. synthesised by SGMS violate a static rule, against 8\% for the generation under grammar. The instructions of SGMS ask for scenarios that cover the variation points of the description, and the constraints of stage 3 are meant to detect the ones that are missing; the results show that this is not sufficient. Two directions seem promising: deriving the scenarios to write from the variation points detected in the description, rather than leaving their choice to the LLM; and letting the synthesiser generalise (an upper bound of $2$ observed in the examples could be proposed as \texttt{*} to the expert, who would accept or reject a scenario that shows it).

\noindent\textbf{The constraints and the repair.} The extraction of constraints and the repair of the scenarios guided by witnesses multiply the number of tokens of SGMS by two to three, for effects that concern mainly the static validity of the models, which the repair improves, and, to a negligible extent, the multiplicities, which the constraints improve. Two factors explain this. First, the constraints are extracted by the same LLM from the same description: they repeat the reading of the description that the scenarios already reflect, and they are themselves wrong in a part of the cases (2\% of the constraints of the administrative processes and 9\% of those of Kourani et al., sec. \ref{sec:repair-design}), so that the LLM is rightly asked to correct only the problems that it considers real. Second, a semantic error of the model is usually a wrong reading of the description, which no check based on the description alone can reveal. For a practitioner, this suggests keeping the repair, which brings the proportion of process models that satisfy the static rules from about one half or two thirds to nine tenths, and to consider the constraints as an option whose cost must be weighed. The same observation holds for $DR$, which uses the same constraints and the same number of rounds, and whose scores remain close to those of $G$.

\noindent\textbf{The grammar of the scenarios.} The specialisation of the grammar to the vocabulary is useful as a safeguard rather than as a source of quality: it makes no difference with an LLM that follows the notation well, and it avoids the failure of up to a third of the runs with an LLM that follows it less well. Since the results of the two LLMs differ on this point, and the behaviour of commercial LLMs changes from one version to the next, a method that does not depend on the discipline of the LLM is preferable for tools.

\noindent\textbf{The views of LSAWfP.} The views of the actors, which make LSAWfP suitable for administrative processes with confidentiality requirements, are reproduced by all the conditions that produce an LSAWfP specification (Jaccard index of $0.998$ on average, and $0.96$ for $U$ and $SG{-}G$, whose failures count as 0); $TR$, which produces a process tree, has no views. When they are stated explicitly in the description, as in our benchmark, their extraction is therefore not a difficulty; the difficulty lies in the control flow.

\noindent\textbf{Implications.} For the builders of MDE tools based on LLMs, the results suggest always constraining the output of the LLM by a grammar, which matters more than the choice between the model and scenarios, and to present the expert with scenarios rather than with the model when the model must be validated. SGMS provides both at a cost comparable to that of validation and repair. For researchers, the recipe of section \ref{sec:recipe} and the evaluation protocol can be reused for other languages; the simulated expert, however, only indicates where the errors are visible, and the actual benefit of the review of scenarios for human experts remains to be measured.

\subsection*{Threats to validity}
\noindent\textbf{Construct validity.} The semantic scores rely on an automatic alignment of names in the open setting; a wrong alignment penalises the scores of a model. The closed setting, in which no alignment is needed, is reported for the benchmarks that allow it.
The semantic scores are reported end-to-end, a run without a model scoring 0; this choice penalises the conditions whose output cannot be parsed, which is the intended behaviour for a generator, and the conditional scores are also published with the replication package. The behavioural comparison uses bounded semantics (loops unfolded once, runs of length at most four): two models that differ only beyond these bounds are considered equivalent. For domain models, the relations and multiplicities are used in place of a behaviour.

\noindent\textbf{Internal validity.} The generation is stochastic: each configuration is repeated five times and the item is the unit of analysis. All the conditions of a language share the same worked example and the same instructions. The reference machines of FSM-Bench-20 and the references of the administrative processes were written by the authors, who also designed SGMS and LSAWfP; to limit this bias, they were checked automatically against the protocol of the benchmark and reviewed by a second author.

\noindent\textbf{External validity.} The benchmarks contain descriptions of moderate size written in English, and the results may not hold for larger systems or for descriptions written by practitioners. Only models of one provider were used, because the method relies on grammar constraints that few commercial APIs offer. Three languages were studied; the recipe states the conditions under which other languages can be addressed. The instantiations leave out parts of the three languages (the data of the tasks in LSAWfP; operations, OCL constraints, aggregation and composition in class diagrams; hierarchical states, actions and timers in state machines), and the results say nothing about them.

\noindent\textbf{Conclusion validity.} Non-parametric tests are used, the $p$-values of the multiple comparisons are adjusted with the Holm procedure, and effect sizes are reported. With seven confirmatory items, the administrative processes give the tests little power: the differences observed on this benchmark are described, but none of them is significant. The absence of significant difference between SGMS and the strongest direct generations is not a proof of equivalence; the effect sizes, negligible or small in almost all cases, indicate however that the differences that could exist are of limited size.

\noindent\textbf{Simulated expert.} The expert of RQ4 is the reference model: it never errs and it is never tired. The results of RQ4 indicate where the errors of a model are visible, not how fast or how reliably a human would find them; a study with practitioners is needed to confirm them.

\noindent\textbf{Reproducibility.} The models of commercial APIs evolve and are retired. The raw outputs of all the calls are published with the replication package, together with the exact identifiers of the models and the dates of the campaign.

%% file: sections/conclusions.tex
\section{Conclusions}\label{sec:Conclusions}
In this paper, we have proposed SGMS, a method for the generation of models by LLMs in which the LLM never writes the abstract model: it writes concrete scenarios under a grammar specialised to the vocabulary of the system, a deterministic synthesiser abstracts them into the model, and the diagnostics of the checks, illustrated by concrete witnesses, guide the repair of the scenarios. We have stated what a modelling language must provide to accommodate the method, instantiated it on LSAWfP process models, UML class diagrams and finite state machines, written the reference machines of FSM-Bench-20, and evaluated the method on four benchmarks with models of OpenAI.
The experiment, carried out with two LLMs on 97 descriptions, shows that SGMS always produces a model of the language and clearly outperforms the unconstrained generation, but that the quality of its models is that of the generation under grammar and of the generation with validation and repair, not better: the inference from examples under-generalises the multiplicities and the interleavings, and the extraction of constraints, which increases the number of tokens by 40\% to 200\%, brings little. Its main benefit lies in the validation: the scenarios of a model show its errors without the false alarms that the review of its abstract elements produces.

Immediate research avenues are the derivation of the scenarios to write from the variation points of the description, and a synthesis that proposes generalisations to the expert; the evaluation of the validation of scenarios with practitioners, which the simulated expert of this study can only approximate; the extension of SGMS to other languages, for instance sequence diagrams, whose scenarios are natural; the use of the views of LSAWfP as a source of constraints (the confidentiality requirements stated in a description); and the coupling of SGMS with the decentralised execution of LSAWfP models, so that a process described in natural language can be specified, checked and executed in a single chain.